\documentclass[aps,prl,twocolumn,10pt,superscriptaddress]{revtex4-2}
\usepackage{header}
\usepackage{adjustbox}
\usepackage{physics}
\newtheorem{theorem}{Theorem}
\newtheorem{lemma}{Lemma}[theorem]

\begin{document}
\title{Limits on Linear-Optical Qudit Fusion with Minimal Ancillas}
\author{G\"ozde \"Ust\"un}
\affiliation{Joint Center for Quantum Information and Computer Science,
NIST/University of Maryland, College Park, Maryland 20742, USA}
\affiliation{(Associate) Nanoscale Device Characterisation Division, National Institute of Standards and Technology,Gaithersburg, Maryland 20899, USA}
\author{Michael J. Gullans}
\affiliation{Joint Center for Quantum Information and Computer Science, NIST/University of Maryland,
College Park, Maryland 20742, USA}
\affiliation{Nanoscale Device Characterisation Division, National Institute of Standards and Technology,Gaithersburg, Maryland 20899, USA}
\begin{abstract}
Qudit fusion is a destructive, probabilistic entangling measurement performed on photonic qudits using linear optics. However, the fundamental limits on its success probability with minimal number of ancillary photons remain an open question. We prove that fusion of two single-photon $d$-rail qudits using an arbitrary ancillary state containing minimal number of photons, $d-2$-photons, satisfies $P_{\mathrm{succ}}\leq1/d$. The bound holds for any fixed passive interferometer followed by photon-number-resolving detection. We further show that the bound holds when local extra-dimensional corrections are used to probabilistically convert non-maximally entangled projections into Bell measurements. 
These results provide a quantitative benchmark for qudit fusion efficiency and inform the design of fault-tolerant architectures for high-dimensional fusion-based quantum computing.
\end{abstract}
\maketitle
Type-II fusion (hereafter fusion) is a probabilistic entangling measurement implemented using linear optics~\cite{Terry_2005}. Its simplest form is a Bell-state measurement, while generalized schemes project onto other maximally entangled states ~\cite{bartolucci2021creationentangledphotonicstates}. 
The success probability of fusion is a key factor in resource-efficient, fault-tolerant fusion-based quantum computing (FBQC) and has been studied extensively for qubits~\cite{bartolucci2021creationentangledphotonicstates,Bartolucci2023, bombin2021interleaving, litinski2022active, bombin2023fault}. For qubit fusion based on Bell-state measurements using only vacuum ancillas, the maximum success probability of distinguishing among the four Bell states is \(50\%\)~\cite{Calsamiglia_2001}. Adding ancillary photonic states can increase this probability substantially
~\cite{Grice,Ewert_2014,bartolucci2021creationentangledphotonicstates}. In principle, sufficiently entangled ancillary states can boost the success probability arbitrarily close to unity~\cite{Ewert_2014}.

Recently, qudit fusion has attracted considerable attention for several reasons. Photons provide a natural platform for realizing qudits~\cite{Paesani, reck1994experimental,rudolph2021everywhereundetectabledistributedquantum, malik2026highdimensionalquantumphotonicsroadmap}: a single photon spread over $d$ optical modes encodes a $d$-dimensional quantum state. Linear optics enables deterministic state preparation and arbitrary single-qudit unitaries~\cite{rudolph2021everywhereundetectabledistributedquantum, Ustun2025, ustun2026foliatedquantumerrorcorrection, Lib_2024}.
Combined with quantum error correction, these encodings can increase the information stored per photon while retaining protection against photon loss. These capabilities motivated the search for efficient qudit fusion operations to explore whether higher-dimensional encodings could improve fusion success probabilities.

Several qudit fusion protocols have been proposed~\cite{l7bg-hc8c, bharos2024efficienthighdimensionalentangledstate, bharoshigh, Luo}. 
Despite substantial improvements over Ref~\cite{Luo}, reported success probabilities remain well below $50\%~$\footnote{Our previous work~\cite{l7bg-hc8c} also clarified that Ref.~\cite{Luo} does not claim a success probability scaling as $1/d^2$; rather it decays exponentially, contrary to statements in subsequent literature}. Furthermore, Ref~\cite{rimock2026generalizedfusionquditgraph} proved that  qudit fusion requires at least $d-2$ ancillary photons. These results raise a natural question: What is the maximum success probability that can be achieved for qudit fusion with only \(d-2\) 
ancillary photons?

In this work, we prove that, for any interferometer 
$U$, qudit fusion using minimal number of ancillary photons, $d-2$ ancillary photons, cannot achieve a success probability greater than $1/d$. We further prove that this bound remains valid even when extra-dimensional corrections (EDCs) are allowed, which converts nonmaximally entangled projections into Bell measurements~\cite{l7bg-hc8c}. 
Our analysis 
does not address the success probabilities
achievable with additional ancillary photons.
By establishing the limit under this resource constraint,
our result addresses a gap in the literature and provides
a quantitative basis for assessing future fusion-based
architectures~\cite{Lib_2024, sophia_2024,Yamazaki,comparingustun, l7bg-hc8c, ustun2026foliatedquantumerrorcorrection}. 
In particular, it offers a baseline for evaluating schemes that
use additional ancillary photons to boost fusion efficiency.
Such schemes must weigh their potential gains in success
probability against the resources needed to prepare and
supply the ancillary states. 

\begin{figure}
    \centering
    \includegraphics[width=\linewidth]{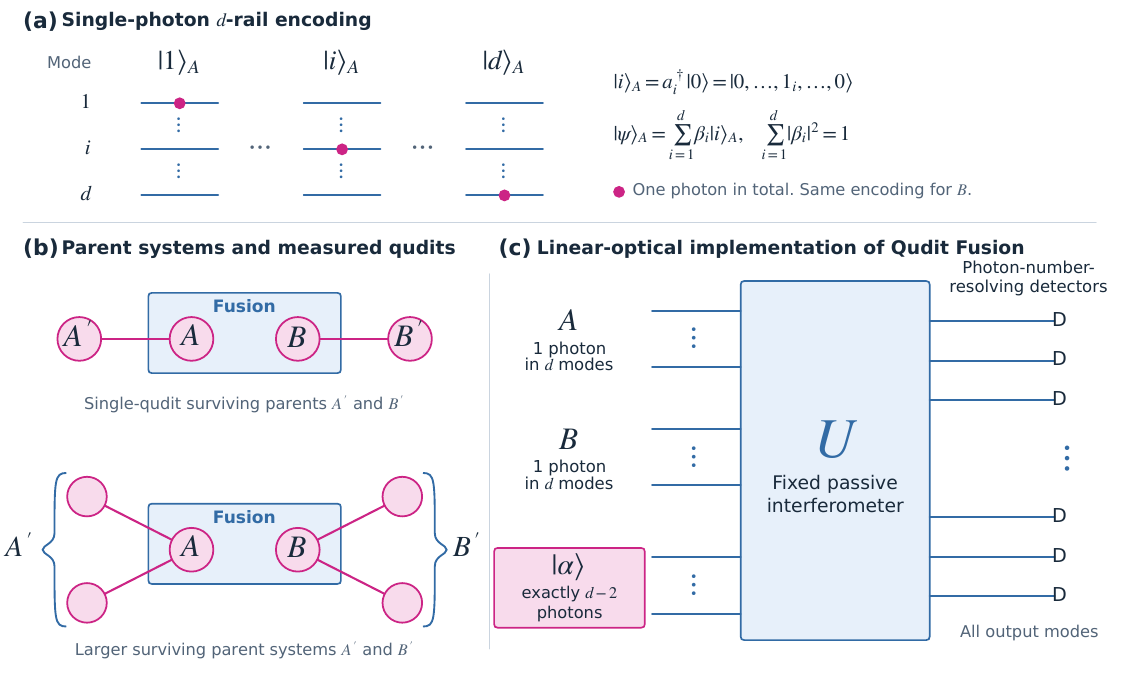}
    \caption{Setup for qudit fusion.
    (a) Single-photon $d$-rail encoding.
        Each basis state $\lvert i\rangle_A$ has one photon in
        mode $i$ and vacuum in the remaining modes, as indicated
        by the filled dots.
    (b) Two examples of graph states to be fused.
    The qudits that undergo fusion are labelled $A$ and $B$.
    Their surviving parent systems are labelled $A'$ and $B'$,
    respectively.
    Each parent system may consist of a single qudit or a larger
    collection of qudits.
    The blue square encloses the qudits involved in the fusion
    operation.
    (c) Expanded view of the fusion operation indicated by the
    blue square in (b).
    The two input qudits and an ancillary state containing exactly
    $d-2$ photons enter a fixed passive interferometer $U$.
    Here, $d$ is the qudit dimension.
    The symbols $D$ denote PNRDs.
    }
    \label{fig:fusionsetup}
\end{figure}

\textit{Setup:}
     We view linear-optical qudits as a generalization of dual-rail qubits, with each single photon encoded across $d$ optical modes (Fig.~\ref{fig:fusionsetup}a).
    For qudit fusion, we consider two such input qudits, denoted by $A$ and $B$ (Fig.~\ref{fig:fusionsetup}b). Their respective basis states are given by
    $
        \ket{i}_A = a_i^\dagger \ket{\mathrm{0}},
        \ket{j}_B = b_j^\dagger \ket{\mathrm{0}},
    $
    where $i,j = 1,\ldots,d$. 
    The ancillary state $\ket{\alpha}$ is an arbitrary normalized
state containing minimal number of, $d-2$, photons in arbitrary number of modes (Fig~\ref{fig:fusionsetup}c). 
    The total number of photons is therefore 
    $
        N = 2+(d-2)=d.$
We apply a single fixed passive linear-optical interferometer $U$ to all input 
    modes, followed by photon-number-resolving detection (PNRD) on all output modes (Fig.~\ref{fig:fusionsetup}c).
     A successful measurement outcome must generate (maximal) entanglement between the two surviving parent systems, up to known local unitary corrections. We refer to the systems associated with $A$ and $B$ as their surviving parent systems, $A'$ and $B'$. Each surviving parent system may be a single qudit or a larger system (Fig.~\ref{fig:fusionsetup}b).

\begin{theorem}
Under the setup defined above, the success probability of linear-optical qudit fusion satisfies
\begin{equation}
        P_{\mathrm{succ}} \leq \frac{1}{d}
\end{equation}
for every allowed interferometer $U$ and ancillary state $\ket{\alpha}$ containing exactly $d-2$ photons. This bound remains valid when local EDCs are allowed. 
\label{thm:main}
\end{theorem}
\textit{The Proof:}
The proof for Theorem~\ref{thm:main} proceeds in two main steps. 
First, we prove that every successful detection pattern contains
exactly one photon in each of $d$ distinct output modes
(collision-free detection; Lemma~\ref{lem:successful-patterns})
and explain why this condition is necessary but not
sufficient for successful fusion.
Second, rather than bounding each successful outcome individually, we group outcomes according to common residual detection patterns. This grouping allows us to 
bound the combined success probability through interferometer unitarity and state normalization 
(Lemma~\ref{lem:residual-pattern-bound}). Summing these bounds over all residual patterns yields the upper bound.
Finally, we use the stronger matrix inequality in Lemma~\ref{lem:global-singular-value-bound} to show that the bound remains valid when EDCs are applied.

\begin{figure}
    \centering
    \includegraphics[width=\linewidth]{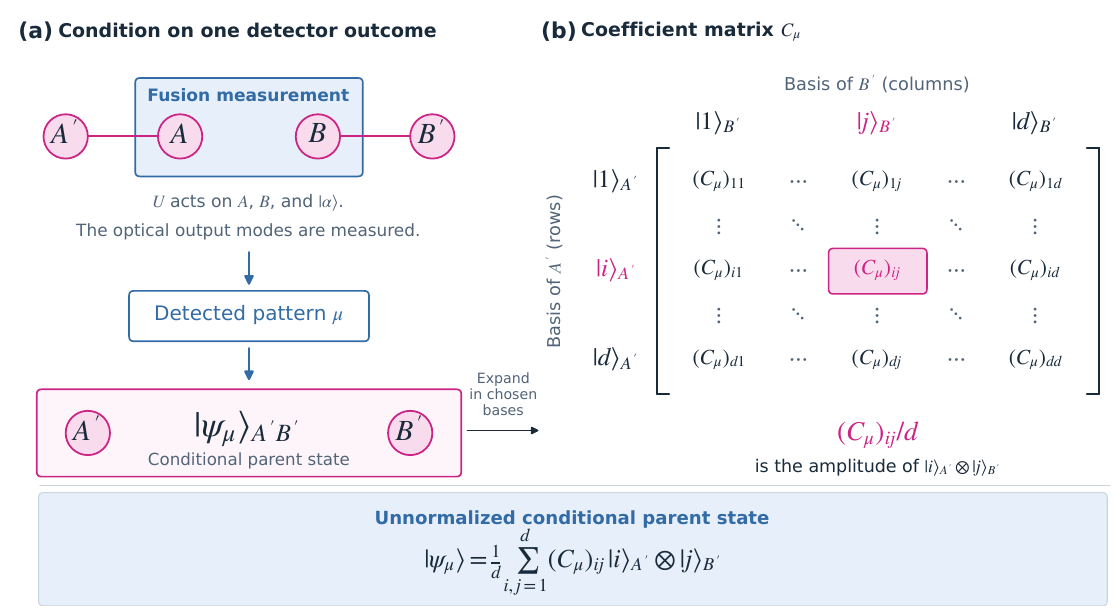}
    \caption{Conditional parent state associated with detector outcome $\mu$.
        (a) The interferometer acts on $A$, $B$, and the ancillary state
        $\lvert\alpha\rangle$.
        Conditioning on the detected pattern $\mu$ gives the
        unnormalized parent state $\lvert\psi_\mu\rangle$.
        (b) The coefficient matrix $C_\mu$ represents this state in
        the chosen parent bases, up to the overall factor $1/d$.
        Its rows label basis states of $A'$, and its columns label
        basis states of $B'$.
        The highlighted entry contributes the amplitude
        $(C_\mu)_{ij}/d$ to
        $\lvert i\rangle_{A'}\otimes\lvert j\rangle_{B'}$.
        }
    \label{fig:conditonal_parent_matrix}
\end{figure}

\textit{Part I: Necessary condition for successful fusion:}
We first express the conditional state of the surviving parent
systems (the joint state left in \(A'\) and \(B'\) after observing a particular detector outcome) in terms of a coefficient matrix (Fig~\ref{fig:conditonal_parent_matrix}). 
This representation allows us to characterize successful fusion through the maximal
entanglement of the parent systems. We then use the rank of this
matrix to derive a necessary, but not sufficient, condition on
successful detection patterns.

\textit{The coefficient matrix:}
We choose orthonormal bases
$\{\lvert i\rangle_{A'}\}_{i=1}^{d}$ and
$\{\lvert j\rangle_{B'}\}_{j=1}^{d}$ 
in the respective surviving parent systems. 
Each input qudit is maximally
entangled with its surviving parent, so the initial state is
$
    \lvert\psi_{\mathrm{in}}\rangle
    =
    \lvert\Phi_d\rangle_{A'A}
    \otimes
    \lvert\Phi_d\rangle_{B'B}
    \otimes
    \lvert\alpha\rangle,
$
where
$
    \lvert\Phi_d\rangle_{A'A}
    =
    \frac{1}{\sqrt{d}}
    \sum_{i=1}^{d}
    \lvert i\rangle_{A'}
    \otimes
    \lvert i\rangle_A,
$
and $\lvert\Phi_d\rangle_{B'B}$ is defined analogously.
Let $a_i^\dagger$ and $b_j^\dagger$ create a photon in
rail $i$ of $A$ and rail $j$ of $B$, respectively.
We denote the vacuum in these input modes by
$\lvert 0\rangle_{AB}$. The initial state can therefore
be written as
\begin{equation}
    \lvert\psi_{\mathrm{in}}\rangle
    =
    \frac{1}{d}
    \sum_{i,j=1}^{d}
    \lvert i\rangle_{A'}
    \otimes
    \lvert j\rangle_{B'}
    \otimes
    a_i^\dagger b_j^\dagger
    \bigl(
        \lvert 0\rangle_{AB}
        \otimes
        \lvert\alpha\rangle
    \bigr).
    \label{eq:in_state}
\end{equation}

Let $\Gamma(U)$ denote the unitary action of the fixed
passive interferometer $U$ on the optical Fock space.
A PNRD outcome $\mu$
corresponds to a normalized output Fock state
$\lvert\mu\rangle$ containing a total of $d$ photons.
We define the associated $d\times d$ coefficient matrix by
\begin{equation}
    (C_\mu)_{ij}
    =
    \langle\mu\rvert
    \Gamma(U)
    a_i^\dagger b_j^\dagger
    \bigl(
        \lvert 0\rangle_{AB}
        \otimes
        \lvert\alpha\rangle
    \bigr).
    \label{eq:coefficient-matrix}
\end{equation}
Thus, $(C_\mu)_{ij}$ is the complex probability amplitude
for detecting outcome $\mu$ when the two input photons
occupy rails $i$ and $j$, respectively, and the ancilla
is prepared in $\lvert\alpha\rangle$.
Conditioning Eq.~\ref{eq:in_state} on outcome $\mu$
gives the unnormalized parent state
$
    \lvert\psi_\mu\rangle
    =
    \frac{1}{d}
    \sum_{i,j=1}^{d}
    (C_\mu)_{ij}
    \lvert i\rangle_{A'}
    \otimes
    \lvert j\rangle_{B'}.
    \label{eq:conditional-parent-state}
$
Since the parent basis states are orthonormal,
the probability of this outcome is
$
    p_\mu
    =
    \langle\psi_\mu\vert\psi_\mu\rangle
    =
    \lVert C_\mu\rVert_F^2/{d^2}.
    \label{eq:outcome-probability}
$
Here, $\lVert C_\mu\rVert_F$ is the Frobenius norm,
defined by
$
    \lVert C_\mu\rVert_F^2
    =
    \sum_{i,j=1}^{d}
    \left|(C_\mu)_{ij}\right|^2
    =
    \operatorname{Tr}
    \left(C_\mu C_\mu^\dagger\right).
$
For an outcome with $p_\mu>0$, the normalized reduced
state of $A'$ is
$
    \rho_{A'}^{(\mu)}
    =
        \operatorname{Tr}_{B'}
        \left(
            \lvert\psi_\mu\rangle
            \langle\psi_\mu\rvert
        \right)/
    p_\mu
    =
        C_\mu C_\mu^\dagger
    /
        \operatorname{Tr}
        \left(C_\mu C_\mu^\dagger\right)
    .
    \label{eq:reduced-parent-state}
$
The conditional parent state is maximally entangled
if and only if $\rho_{A'}^{(\mu)}=I_d/d$.
Equivalently, a successful outcome satisfies
\begin{equation}
    C_\mu C_\mu^\dagger
    =
    \lambda_\mu I_d,
    \qquad
    \lambda_\mu>0,
    \label{eq:maximal-entanglement-condition}
\end{equation}
where $I_d$ is the identity on the selected
$d$-dimensional parent subspace. 
For a successful outcome, all singular values of
$C_\mu$ equal $\sqrt{\lambda_\mu}$.
In particular, every successful outcome must satisfy
$
    \operatorname{rank}(C_\mu)=d.
    \label{eq:successful-outcome-rank}
$
This full-rank condition is necessary but not sufficient
for success, since it does not require the singular
values to be equal.
For a successful outcome, the probability simplifies to
$
    p_\mu
    =
        \operatorname{Tr}
        \left(\lambda_\mu I_d\right)
    /{d^2}
    =
   \lambda_\mu/{d}.
    \label{eq:successful-outcome-probability}
$
Let $\mathcal{S}$ denote the set of successful
detection outcomes. The total fusion success probability is
$
    P_{\mathrm{succ}}
    =
    \sum_{\mu\in\mathcal{S}}p_\mu
    =
    \frac{1}{d}
    \sum_{\mu\in\mathcal{S}}\lambda_\mu.
    \label{eq:total-success-probability}
$

\textit{Separating the first input photon: }We separate the contribution of the first input photon from
the remaining optical input. Let $m$ denote the total number
of optical modes, and let $X\in\mathbb{C}^{m\times d}$ contain
the $d$ columns of $U$ corresponding to the input rails of $A$.
The creation operators of these rails transform as
\begin{equation}
    \Gamma(U)a_i^\dagger\Gamma(U)^\dagger
    =
    \sum_{r=1}^{m} X_{ri}c_r^\dagger,
    \qquad i=1,\ldots,d,
    \label{eq:first_input_Red}
\end{equation}
where $c_r^\dagger$ creates a photon in output mode $r$.
Since $U$ is unitary, the columns of $X$ are orthonormal:
$
    X^\dagger X=I_d.
    \label{eq:input-column-orthonormality}
$
For each output mode $r$, we define the column vector $\vec{x}_r$.
This vector is the transpose, rather than the Hermitian
conjugate, of the $r$th row of $X$.
Column orthonormality therefore gives
\begin{equation}
    \sum_{r=1}^{m}
    \vec{x}_r\vec{x}_r^\dagger
    =
    \left(X^\dagger X\right)^T
    =
    I_d.
    \label{eq:mode-vector-completeness}
\end{equation}
To keep the vacuum factors explicit, we write
$    \lvert\alpha_0\rangle
    =
    \lvert 0\rangle_{AB}
    \otimes
    \lvert\alpha\rangle,$
where $\lvert\alpha\rangle$ is the normalized ancillary state
defined above. We introduce the auxiliary output states
\begin{equation}
    \lvert\chi_j\rangle
    =
    \Gamma(U)b_j^\dagger\lvert\alpha_0\rangle,
    \qquad j=1,\ldots,d.
    \label{eq:gamma_b}
\end{equation}
Each state contains $1+(d-2)=d-1$ photons because the
interferometer preserves photon number. 
The ancillary photons occupy modes disjoint from the
input rails of $B$, so
$b_j\lvert\alpha_0\rangle=0$ for every $j$.
Using the unitarity of $\Gamma(U)$ and the bosonic
commutation relation $[b_j,b_k^\dagger]=\delta_{jk}I$,
we obtain
    $\langle\chi_j\vert\chi_k\rangle
    =\delta_{jk}.$
The auxiliary states are normalized and mutually
orthogonal: we can simply write $\langle\chi_j\vert\chi_j\rangle =1$
Combining Eqs.~\ref{eq:coefficient-matrix},
\ref{eq:first_input_Red}, and \ref{eq:gamma_b}, we obtain
\begin{equation}
\begin{aligned}
    (C_\mu)_{ij}
    &=
    \langle\mu\rvert
    \bigl[
        \Gamma(U)a_i^\dagger\Gamma(U)^\dagger
    \bigr]
    \lvert\chi_j\rangle
    =
    \sum_{r=1}^{m}
    X_{ri}
    \langle\mu\rvert c_r^\dagger\lvert\chi_j\rangle.
\end{aligned}
    \label{eq:coefficient-matrix-separated}
\end{equation}
This expression separates the dependence on the first
input rail $i$, carried by $X_{ri}$, from the amplitudes
associated with the second input photon and the ancilla.
It provides the starting point for the rank constraint
and the subsequent bound on the total success probability.
\begin{lemma}Successful detection patterns: 
    \label{lem:successful-patterns}
    Every successful detection pattern contains exactly one
    photon in each of $d$ distinct output modes.
\end{lemma}
Suppose a detector outcome $\mu$ occupies $M'$ distinct output modes. We expand the creation operator of the first input photon over the output modes. Grouping the resulting terms by occupied output mode expresses $C_\mu$ as a sum of at most $M'$ matrices of rank at most one. Therefore,
$
    \operatorname{rank}(C_\mu)\leq M'.
$
The Schmidt rank of the conditional parent state equals the rank of $C_\mu$. A maximally entangling outcome therefore requires
$
    \operatorname{rank}(C_\mu)=d.
$
Thus, $M'\geq d$. Since exactly $d$ photons are detected, at most $d$ output modes can be occupied, so $M'=d$. Every successful pattern must therefore contain exactly one photon in each of $d$ distinct output modes.
\begin{proof}
Let a normalized detector Fock state be
$
    \lvert\mu\rangle
    =
    \lvert n_1,\ldots,n_m\rangle,
    \qquad
    \sum_{r=1}^{m}n_r=d.
$
Here, $m$ is the number of output modes, and $n_r$ is
the nonnegative integer occupation of mode $r$.
We define the occupied-mode set and its size as
$
    \Omega_\mu
    =
    \{r\in\{1,\ldots,m\}:n_r>0\},
    \qquad
    M'=\left|\Omega_\mu\right|.
$ For an occupied output mode, the creation operator satisfies
\begin{equation}
    \langle\mu\rvert c_r^\dagger
    =
    \sqrt{n_r}\,
    \langle\mu-\vec{e}_r\rvert,
    \qquad
    r\in\Omega_\mu,
    \label{eq:fock-bra-creation}
\end{equation}
where $\vec{e}_r$ is the $r$th unit vector in
occupation-number space. Thus,
$\lvert\mu-\vec{e}_r\rangle$ denotes the normalized Fock
state with one fewer photon in mode $r$.
For an unoccupied mode, $n_r=0$ and
$\langle\mu\rvert c_r^\dagger=0$.
Substituting Eq.~\ref{eq:fock-bra-creation} into
Eq.~\ref{eq:coefficient-matrix-separated} gives
$
    (C_\mu)_{ij}
    =
    \sum_{r\in\Omega_\mu}
    X_{ri}\sqrt{n_r}\,
    \langle\mu-\vec{e}_r\vert\chi_j\rangle.
    \label{eq:occupied-mode-expansion}
$
For each occupied mode $r$, we define
$\vec{w}_{\mu,r}\in\mathbb{C}^{d}$ by
$
    (\vec{w}_{\mu,r})_j
    =
    \sqrt{n_r}\,
    \langle\mu-\vec{e}_r\vert\chi_j\rangle,
    \qquad
    j=1,\ldots,d.
    \label{eq:occupied-mode-amplitude-vector}
$
Using the previously defined vectors $\vec{x}_r$,
we can therefore write
\begin{equation}
    C_\mu
    =
    \sum_{r\in\Omega_\mu}
    \vec{x}_r\vec{w}_{\mu,r}^{\,T}.
    \label{eq:coefficient-rank-decomposition}
\end{equation}
The ordinary transpose appears here because the matrix
entries are products $X_{ri}(\vec{w}_{\mu,r})_j$,
without additional complex conjugation.
Each outer product in
Eq.~\ref{eq:coefficient-rank-decomposition} has rank
at most one. The rank of their sum cannot exceed the
sum of their ranks, so
$
    \operatorname{rank}(C_\mu)\leq M'.
    \label{eq:occupied-mode-rank-bound}
$
For a successful outcome,
Eq.~\ref{eq:maximal-entanglement-condition} requires
$\operatorname{rank}(C_\mu)=d$.
Since there are exactly $d$ photons,
$
    d
    =
    \operatorname{rank}(C_\mu)
    \leq M'
    \leq d.
$
Hence, $M'=d$. The conditions
$\sum_{r=1}^{m}n_r=d$ and $|\Omega_\mu|=d$ then imply
$n_r=1$ for every $r\in\Omega_\mu$.
\end{proof}
Collision-free detection is therefore necessary, but not
sufficient, for successful fusion. Because detecting the $d$ photons in distinct modes makes Schmidt rank $d$ possible, but successful fusion also requires all $d$ Schmidt coefficients to be equal.
For a successful pattern, Eq.~\ref{eq:maximal-entanglement-condition} must
still hold. We can label every potentially
successful outcome by a set
$
    S\subseteq\{1,\ldots,m\},
    \qquad
    |S|=d.
$
The associated normalized Fock state is
$
    \lvert S\rangle
    =
    \prod_{r\in S}c_r^\dagger
    \lvert\mathrm{vac}\rangle.
$

\textit{Part II: Residual patterns:}
We now group collision-free detection outcomes through common
residual patterns. A residual pattern is obtained by omitting
one occupied mode from a full detection pattern. 
The resulting amplitude
vectors allow us to bound the combined success weight
of outcomes that share a residual pattern.

\textit{Defining residual patterns:}
For every set $T\subseteq\{1,\ldots,m\}$ containing $d-1$
distinct output modes, we define the normalized Fock state
$
    \lvert T\rangle
    =
    \prod_{t\in T}
    c_t^\dagger
    \lvert\mathrm{vac}\rangle.
    \label{eq:residual-pattern-state}
$ Each mode in $T$ contains exactly one photon, while all other
output modes are empty. We associate $T$ with a residual
amplitude vector $\vec{v}_T\in\mathbb{C}^{d}$, defined by
$
    (\vec{v}_T)_j
    =
    \langle T\vert\chi_j\rangle,
    \qquad j=1,\ldots,d.
    \label{eq:residual-amplitude-vector}
$
This vector collects the amplitudes for the second input
photon and the ancillary photons to occupy the residual
pattern $T$, with $j$ specifying the input rail of $B$.
The collision-free states $\lvert T\rangle$
form an orthonormal subset of the $(d-1)$-photon Fock basis.
Normalization of $\lvert\chi_j\rangle$ therefore gives
$
    \sum_{|T|=d-1}
    \left|
        \langle T\vert\chi_j\rangle
    \right|^2
    \leq 1,
    \label{eq:residual-normalization}
$
where the sum runs over all $(d-1)$-element subsets of
the output modes. Summing over $j=1,\ldots,d$ yields
\begin{equation}
\begin{aligned}
    \sum_{|T|=d-1}
    \lVert\vec{v}_T\rVert^2
    &=
    \sum_{j=1}^{d}
    \sum_{|T|=d-1}
    \left|
        \langle T\vert\chi_j\rangle
    \right|^2
    \leq d.
\end{aligned}
    \label{eq:total-residual-weight}
\end{equation}
The bound need not be saturated because the auxiliary states
may also have probability weight on outcomes with photon
collisions, which are excluded from these sums.
For a collision-free $d$-photon pattern $S$, the
creation-operator identity reduces to
\begin{equation}
    \langle S\rvert c_r^\dagger
    =
    \begin{cases}
        \langle S\setminus\{r\}\rvert,
        & r\in S,\\[4pt]
        0,
        & r\notin S.
    \end{cases}
    \label{eq:collision-free-creation}
\end{equation}
For $r\in S$, the occupation factor is $\sqrt{n_r}=1$.
This factor depends on the occupation of mode $r$,
not on the total photon number $d$.
Substituting this identity into
Eq.~\ref{eq:coefficient-matrix-separated} gives
$
    (C_S)_{ij}
    =
    \sum_{r\in S}
    X_{ri}
    \langle S\setminus\{r\}\vert\chi_j\rangle
    =
    \sum_{r\in S}
    X_{ri}
    \bigl(\vec{v}_{S\setminus\{r\}}\bigr)_j.
    \label{eq:collision-free-coefficients}
$
Using the vectors $\vec{x}_r$ defined above, we obtain
\begin{equation}
    C_S
    =
    \sum_{r\in S}
    \vec{x}_r
    \vec{v}_{S\setminus\{r\}}^{\,T}.
    \label{eq:residual-matrix-expansion}
\end{equation}
The ordinary transpose ensures that each outer product
has entries
$X_{ri}\bigl(\vec{v}_{S\setminus\{r\}}\bigr)_j$,
without additional complex conjugation.
The crucial observation is that all completions
$S=T\cup\{r\}$, with $r\notin T$, share the same residual
vector $\vec{v}_T$. Specifically, each coefficient matrix
contains the term $\vec{x}_r\vec{v}_T^{\,T}$, while its
remaining terms may depend on the completing mode $r$.
Next, we isolate the term containing
$\vec{v}_T$ and bound the combined success weight of
all successful completions of $T$.
\begin{lemma}
    \label{lem:residual-pattern-bound}
    The upper bound: 
    Let $\mathcal{S}$
    denote the set of successful detection patterns.
    For each residual pattern
    $T\subseteq\{1,\ldots,m\}$ with $|T|=d-1$, let
    $\vec{v}_T\in\mathbb{C}^{d}$ be the residual amplitude
    vector defined by
    $
        (\vec{v}_T)_j
        =
        \langle T\vert\chi_j\rangle,
        \qquad j=1,\ldots,d.$
    
    The successful completions of $T$ satisfy
    \begin{equation}
        \sum_{\substack{
            r\notin T\\
            T\cup\{r\}\in\mathcal{S}
        }}
        \lambda_{T\cup\{r\}}
        \leq
        \lVert\vec{v}_T\rVert^2,
        \label{eq:residual-pattern-lemma-bound}
    \end{equation}
    where $\lambda_S>0$ is defined by
    $C_SC_S^\dagger=\lambda_S I_d$ for a successful
    pattern $S$.
\end{lemma}

\begin{proof}
We fix a residual pattern $T\subseteq\{1,\ldots,m\}$ with
$|T|=d-1$. The vectors $\{\vec{x}_t:t\in T\}$ span a
subspace of dimension at most $d-1$ in $\mathbb{C}^{d}$.
Their orthogonal complement therefore contains a unit
vector $\vec{g}_T$ satisfying
$
    \lVert\vec{g}_T\rVert=1,
    \qquad
    \vec{g}_T^\dagger\vec{x}_t=0
    \quad
    \text{for all }t\in T.
$
We choose this vector once for the fixed residual pattern
$T$ and use the same vector for every possible completing
mode.

Let $r\notin T$, and consider the collision-free pattern
$S=T\cup\{r\}$. Left-multiplying
Eq.~\ref{eq:residual-matrix-expansion} by
$\vec{g}_T^\dagger$ eliminates every term indexed by a
mode in $T$. Only the term containing the shared residual
vector $\vec{v}_T$ remains:
\begin{equation}
    \vec{g}_T^\dagger C_{T\cup\{r\}}
    =
    \left(\vec{g}_T^\dagger\vec{x}_r\right)
    \vec{v}_T^{\,T}.
    \label{eq:g_t}
\end{equation}

Suppose this completed pattern is successful, so that
$
    C_{T\cup\{r\}}
    C_{T\cup\{r\}}^\dagger
    =
    \lambda_{T\cup\{r\}}I_d,
    \qquad
    \lambda_{T\cup\{r\}}>0.
$
Equating the squared norm of left-hand side and right-hand side of Eq.~\ref{eq:g_t} gives
\begin{equation}
    \lambda_{T\cup\{r\}}
    =
    \left|
        \vec{g}_T^\dagger\vec{x}_r
    \right|^2
    \lVert\vec{v}_T\rVert^2
    \label{eq:successful-completion-weight}
\end{equation}
for every successful completion of $T$.
Let $\mathcal{S}$ denote the set of successful collision-free
patterns. We sum Eq.~\ref{eq:successful-completion-weight}
over all modes that complete $T$ to a pattern in
$\mathcal{S}$. Since each summand is nonnegative,
extending the resulting sum to all output modes gives
$
    \sum_{\substack{
        r\notin T\\
        T\cup\{r\}\in\mathcal{S}
    }}
    \lambda_{T\cup\{r\}}
    =
    \lVert\vec{v}_T\rVert^2
    \sum_{\substack{
        r\notin T\\
        T\cup\{r\}\in\mathcal{S}
    }}
    \left|
        \vec{g}_T^\dagger\vec{x}_r
    \right|^2
    \leq
    \lVert\vec{v}_T\rVert^2
    \sum_{r=1}^{m}
    \left|
        \vec{g}_T^\dagger\vec{x}_r
    \right|^2.$
The completeness relation in
Eq.~\ref{eq:mode-vector-completeness} implies
$
    \sum_{r=1}^{m}
    \left|
        \vec{g}_T^\dagger\vec{x}_r
    \right|^2
    =
    \vec{g}_T^\dagger I_d\vec{g}_T
    =1.
$
We therefore obtain the central inequality
\begin{equation}
    \sum_{\substack{
        r\notin T\\
        T\cup\{r\}\in\mathcal{S}
    }}
    \lambda_{T\cup\{r\}}
    \leq
    \lVert\vec{v}_T\rVert^2.
    \label{eq:central_ineq}
\end{equation}
Thus, the total success weight of all successful
completions of a fixed residual pattern is bounded by
the squared norm of its residual amplitude vector.
\end{proof}
We sum Eq.~\ref{eq:central_ineq} over all residual
patterns of size $d-1$. Applying the normalization bound
in Eq.~\ref{eq:total-residual-weight} gives
$
    \sum_{|T|=d-1}
    \sum_{\substack{
        r\notin T\\
        T\cup\{r\}\in\mathcal{S}
    }}
    \lambda_{T\cup\{r\}}
    \leq
    \sum_{|T|=d-1}
    \lVert\vec{v}_T\rVert^2
    \leq d.
$
Every successful pattern $S\in\mathcal{S}$ contains
exactly $d$ distinct occupied modes. It therefore appears
exactly $d$ times in the double sum, once for each choice
of $r\in S$ with $T=S\setminus\{r\}$. Consequently,
$
    d\sum_{S\in\mathcal{S}}\lambda_S
    =
    \sum_{|T|=d-1}
    \sum_{\substack{
        r\notin T\\
        T\cup\{r\}\in\mathcal{S}
    }}
    \lambda_{T\cup\{r\}}
    \leq d,
$
and hence
$
    \sum_{S\in\mathcal{S}}\lambda_S\leq 1.
$
This counting does not distinguish photons physically.
It counts the $d$ ways of omitting one occupied mode
from a collision-free detection pattern.
Finally, 
using the total success probability formula,
$
    P_{\mathrm{succ}}
    =
    \frac{1}{d}
    \sum_{S\in\mathcal{S}}\lambda_S
    \leq
    \frac{1}{d}.
$ With this, we have proven the Theorem~\ref{thm:main}.

The residual-pattern argument also bounds the smallest singular
values of all collision-free coefficient matrices, yielding the
stronger inequality stated in
Lemma~\ref{lem:global-singular-value-bound}.
\begin{lemma}
    \label{lem:global-singular-value-bound}
    A stronger intermediate matrix inequality: Under the stated resource assumptions, let $C_S$ denote
    the coefficient matrix associated with a collision-free
    detection pattern $S\subseteq\{1,\ldots,m\}$ containing
    $d$ occupied modes.
    The squared smallest singular values satisfy
    \begin{equation}
        \sum_{\substack{
            S\subseteq\{1,\ldots,m\}\\
            |S|=d
        }}
        \sigma_{\min}(C_S)^2
        \leq 1,
        \label{eq:global-singular-value-lemma-bound}
    \end{equation}
    where $\sigma_{\min}(C_S)$ is the smallest singular
    value of $C_S$.
    The sum includes every collision-free $d$-photon
    pattern, irrespective of whether its conditional
    parent state is maximally entangled.
\end{lemma}
Unlike the previous derivation, this bound does not require
the corresponding outcomes to be successful. The
success-probability bound follows by restricting the
resulting sum to successful outcomes. Furthermore, this matrix inequality bound remains valid when
local extra-dimensional corrections are applied; the proof
of Lemma~\ref{lem:global-singular-value-bound} and the derivation of this extension are given
in End Matter.

\textit{Conclusion:}
The question of how efficiently qudit fusion can be performed has motivated several previous studies~\cite{Ustun2025, ustun2026foliatedquantumerrorcorrection, comparingustun, rimock2026generalizedfusionquditgraph, ustun2026hardware}. We answer this question within the resource model considered here.
For any fixed passive interferometer $U$ and an arbitrary
ancillary state $\lvert\alpha\rangle$ containing
exactly $d-2$ photons, we proved
$
    P_{\mathrm{succ}}
    \leq \frac{1}{d}.
$
We further proved that this bound holds even when EDCs are used to probabilistically convert non-maximally entangled output states into maximally entangled ones.
This dimension-dependent bound establishes a rigorous
limitation on maximally entangling qudit fusion under
the stated resource constraints. We emphasize that this is an upper bound whose attainability has not been established. The best known protocols achieve success probabilities of $2/d^2$ for even $d$ and $2/(d(d+1))$ for odd $d$. 
This result limits a fusion primitive, not the prospects
of qudit FBQC. It motivates the joint design of resource
states (with the help of quantum emitters)~\cite{bombin2023fault, comparingustun, L_bl_2024}, error-correction schemes~\cite{ustun2026foliatedquantumerrorcorrection, Chen_2026}, and fusion protocols~\cite{PRXQuantum.6.020304, PhysRevA.111.052604,Meng:2023gcd}
with additional ancillary photons and boosting schemes. Our future work will
focus on these three directions to develop fault-tolerant
qudit FBQC architectures.
Higher-dimensional resources offer another direction:
fusion onto qubit subspaces can achieve success
probabilities approaching unity~\cite{Yamazaki}.
This motivates exploring whether fusion onto
$d$-dimensional subspaces, with $d>2$, can similarly
benefit from resources of dimension $D\gg d$.
We leave the construction and analysis of such protocols
to future work. 

\textit{Acknowledgment}
G.\"U thanks Jason Saied for carefully reading the manuscript, suggesting to add the extra dimensional corrections and for his feedback on the draft. G. \"U. thanks Simon J. Devitt for the insightful discussion that helped bring this research question to light. This research was sponsored in part by the U.S. Army Research Office (ARO) grant W911NF-23-1-0242 and W911NF- 23-10258. 

\textit{AI Disclosure:} This manuscript was edited with the assistance of ChatGPT, developed by OpenAI. ChatGPT was used to refine language, improve clarity, and enhance readability in accordance with the authors’ instructions. All content, scientific claims, and conclusions have been reviewed and verified by the authors to ensure accuracy and originality.
\bibliography{refs}
\section*{End Matter}\label{sec:app}
We provide the proof of Lemma~\ref{lem:global-singular-value-bound}
and its application to local extra-dimensional corrections.
We first establish the bound on the smallest singular values
of the coefficient matrices.
We then use this inequality to bound the total fusion success
probability after local correction.

\begin{proof}[Proof of Lemma~\ref{lem:global-singular-value-bound}]
\label{prf:lemma3}Fix a residual pattern $T$ with $|T|=d-1$, and choose
the unit vector $\vec{g}_T$ defined in the preceding
subsection. This vector is orthogonal to every
$\vec{x}_t$ with $t\in T$ and remains fixed for all
completing modes $r\notin T$. Since
$\sigma_{\min}(C_{T\cup\{r\}})^2$ is the smallest
eigenvalue of
$C_{T\cup\{r\}}C_{T\cup\{r\}}^\dagger$,
the Rayleigh-quotient bound gives
$
    \sigma_{\min}(C_{T\cup\{r\}})^2
    \leq
    \vec{g}_T^\dagger
    C_{T\cup\{r\}}
    C_{T\cup\{r\}}^\dagger
    \vec{g}_T.
    \label{eq:smallest-singular-value-rayleigh}
$
Applying Eq.~\ref{eq:g_t} yields
$
    \sigma_{\min}(C_{T\cup\{r\}})^2
    \leq
    \left|
        \vec{g}_T^\dagger\vec{x}_r
    \right|^2
    \lVert\vec{v}_T\rVert^2.
    \label{eq:smallest-singular-value-residual}
$
This inequality holds for every completion of $T$,
whether or not that completion is successful.
We first sum over all completing modes $r\notin T$.
The orthogonality of $\vec{g}_T$ to the vectors
indexed by $T$, together with
Eq.~\ref{eq:mode-vector-completeness}, gives
\begin{equation}
\begin{aligned}
    \sum_{r\notin T}
    \left|
        \vec{g}_T^\dagger\vec{x}_r
    \right|^2
    =
    \sum_{r=1}^{m}
    \left|
        \vec{g}_T^\dagger\vec{x}_r
    \right|^2
    =
    \vec{g}_T^\dagger
    \left(
        \sum_{r=1}^{m}
        \vec{x}_r\vec{x}_r^\dagger
    \right)
    \vec{g}_T
    &=1.
\end{aligned}
\end{equation}
Consequently,
\begin{equation}
\begin{aligned}
    \sum_{r\notin T}
    \sigma_{\min}(C_{T\cup\{r\}})^2
    \leq
    \lVert\vec{v}_T\rVert^2
    \sum_{r\notin T}
    \left|
        \vec{g}_T^\dagger\vec{x}_r
    \right|^2
    =
    \lVert\vec{v}_T\rVert^2.
\end{aligned}
    \label{eq:residual-singular-value-bound}
\end{equation}

We next sum over all residual patterns of size $d-1$.
Every $d$-mode set $S$ appears exactly $d$ times, once
for each choice of $r\in S$ with $T=S\setminus\{r\}$.
Using the normalization bound in
Eq.~\ref{eq:total-residual-weight}, we obtain
\begin{equation}
\begin{aligned}
    d\sum_{|S|=d}\sigma_{\min}(C_S)^2
    &=
    \sum_{|T|=d-1}
    \sum_{r\notin T}
    \sigma_{\min}(C_{T\cup\{r\}})^2
    \leq d.
\end{aligned}
\end{equation}
Here, the sums over $S$ and $T$ run over all subsets
of $\{1,\ldots,m\}$ of the specified sizes.
Dividing by $d$ gives
\begin{equation}
        \sum_{|S|=d}
        \sigma_{\min}(C_S)^2
        \leq 1.
    \label{eq:total-singular-value-bound}
\end{equation}
\end{proof}
For a successful outcome $S\in\mathcal{S}$,
Eq.~\ref{eq:maximal-entanglement-condition} implies
$
    \sigma_{\min}(C_S)^2=\lambda_S.
$
The total success probability therefore satisfies
$
    P_{\mathrm{succ}}
    =
    \frac{1}{d}
    \sum_{S\in\mathcal{S}}\lambda_S
    \leq
    \frac{1}{d}
    \sum_{|S|=d}
    \sigma_{\min}(C_S)^2
    \leq
    \frac{1}{d}.$
The first inequality follows because successful patterns
form a subset of all collision-free patterns and every
summand is nonnegative.
Thus, Eq.~\ref{eq:total-singular-value-bound} recovers
the success-probability bound while also constraining
the coefficient matrices of unsuccessful collision-free
outcomes.

\textit{EDCs preserve the bound:}
\label{sec:edc-fusion-bound}
The stronger matrix inequality also bounds the success probability of fusion followed
by EDC framework~\cite{l7bg-hc8c}.
Such corrections act on the surviving parent systems and may depend on the detection outcome. 
We retain the fixed fusion interferometer
and the $d-2$-photon ancillary input, while allowing these
subsequent corrections without supplying additional
entanglement between the parents. It is a natural technique in linear optics that converts nonmaximally entangled projections into Bell measurements. The details of the framework is explained in detail in~\cite{l7bg-hc8c}.
For a detection outcome $\mu$ with $p_\mu>0$, the
normalized conditional parent state is
$
    \lvert\Psi_\mu\rangle
    =
    1/{\lVert C_\mu\rVert_F}
    \sum_{i,j=1}^{d}
    (C_\mu)_{ij}
    \lvert i\rangle_{A'}
    \lvert j\rangle_{B'}.
    \label{eq:edc-normalized-parent-state}
$
Here, the factor $1/d$ in the unnormalized state cancels
upon division by
$\sqrt{p_\mu}=\lVert C_\mu\rVert_F/d$.
The Schmidt coefficients of this state are
$s_{\mu,k}=\sigma_k(C_\mu)/\lVert C_\mu\rVert_F$,
where we order the singular values increasingly.
In particular, its smallest Schmidt coefficient is
$s_{\mu,1}=\sigma_{\min}(C_\mu)/\lVert C_\mu\rVert_F$.
The target maximally entangled state has $d$ equal
squared Schmidt coefficients, each equal to $1/d$.
Vidal's theorem~\cite{vidal1999entanglement} therefore
gives the optimal conditional conversion probability
\[
    q_\mu^{\mathrm{opt}}
    =
    \min_{1\leq t\leq d}
    \frac{
        \displaystyle\sum_{k=1}^{t}s_{\mu,k}^2
    }{t/d}
    =
    d\,s_{\mu,1}^2
    =
    \frac{
        d\,\sigma_{\min}(C_\mu)^2
    }{
        \lVert C_\mu\rVert_F^2
    }.
    \label{eq:edc-conditional-probability}
\]
The minimum occurs at $t=1$ because the average of
the first $t$ squared Schmidt coefficients is at least
$s_{\mu,1}^2$.
Multiplying by the detection probability gives the
optimal joint probability of obtaining outcome $\mu$
and successfully correcting its parent state:
\[
    p_\mu q_\mu^{\mathrm{opt}}
    =
    \frac{\lVert C_\mu\rVert_F^2}{d^2}
    \frac{
        d\,\sigma_{\min}(C_\mu)^2
    }{
        \lVert C_\mu\rVert_F^2
    }
    =
    \frac{\sigma_{\min}(C_\mu)^2}{d}.
    \label{eq:edc-joint-probability}
    \]
Outcomes containing photon collisions have
$\operatorname{rank}(C_\mu)<d$ and cannot be corrected
to a state of Schmidt rank $d$ by local operations.
They therefore contribute zero to the corrected success
probability. Applying
Eq.~\ref{eq:total-singular-value-bound} to the remaining
collision-free outcomes gives
\begin{equation}
\begin{aligned}
    P_{\mathrm{fusion+EDC}}
    &\leq
    \sum_{\mu:\,p_\mu>0}
    p_\mu q_\mu^{\mathrm{opt}}
    =
    \frac{1}{d}
    \sum_{|S|=d}
    \sigma_{\min}(C_S)^2
    \leq
    \frac{1}{d}.
\end{aligned}
    \label{eq:edc-total-bound}
\end{equation}
The sum over $S$ includes all collision-free outcomes,
whether or not they are maximally entangled before
correction. EDCs can recover
otherwise unsuccessful full-rank outcomes, but their
probabilistic cost is already included in this bound.\\
\end{document}